\documentclass[sigconf]{acmart}
\setcopyright{none}
\acmConference[IWSiB '27]{International Workshop on Software-intensive Business}{2027}{}
\acmBooktitle{Proceedings of the International Workshop on Software-intensive Business (IWSiB '27)}
\usepackage{tabularx}
\usepackage{booktabs}
\usepackage{array}

\newcommand{\SupplementaryTables}{\href{https://shorturl.at/v3nYO}{Supplementary Tables~S1 and~S2}}
\begin{document}
\title{6G-SBRM: 6G Software Business Readiness Model—From Awareness to Optimization}
\author{Muhammad Zohaib}
\email{muhammad.zohaib@lut.fi}
\orcid{0009-0007-7478-5671}
\affiliation{\institution{Software Engineering Department, LUT University}\city{Lappeenranta}\state{South Karelia}\country{Finland}}
\author{Muhammad Azeem Akbar}
\email{Azeem.akbar@lut.fi}
\orcid{0000-0002-4906-6495}
\affiliation{\institution{Software Engineering Department, LUT University}\city{Lappeenranta}\state{South Karelia}\country{Finland}}
\author{Sami Hyrynsalmi}
\email{sami.hyrynsalmi@lut.fi}
\orcid{0000-0002-5073-3750}
\affiliation{\institution{Software Engineering Department, LUT University}\city{Lappeenranta}\state{South Karelia}\country{Finland}}
\begin{abstract}
\textbf{Context:} Sixth-generation (6G) networks are expected to enable intelligent, distributed, and software-intensive services, creating new business opportunities. However, technological uncertainty, ecosystem dependencies, and organizational challenges complicate readiness for emerging 6G software businesses. Existing research offers limited structured guidance for assessing and improving such readiness. \textbf{Objective:} This study develops a preliminary 6G Software Business Readiness Model (6G-SBRM) that organizes critical factors and associated practices into progressive organizational readiness levels. \textbf{Method:} A multivocal literature review (MLR) synthesized academic and grey literature to identify success factors, challenges, and best practices. The findings were consolidated into critical success factors (CSFs) and critical challenges (CCHs), and relevant practices were mapped to them. Drawing on the staged maturity concept of Capability Maturity Model Integration (CMMI), the researchers proposed five readiness levels. A five-member focus group subsequently reviewed the assignment of critical factors to these levels, informing preliminary refinement of the model. \textbf{Results:} The MLR yielded 31 success factors and 19 challenges, synthesized into nine proposed CSFs and eleven CCHs. It also identified 27 best practices, of which 25 were included in the core factor–practice mappings; two remained context-dependent. The resulting model comprises five levels: Awareness, Experimentation, Structured Development, Ecosystem Integration, and Optimization. \textbf{Conclusion:} The proposed 6G-SBRM offers an evidence-informed framework for discussing organizational readiness gaps and prioritizing improvement activities. The model is intended for software organizations navigating emerging, interconnected technical, commercial, and regulatory environments. Its factor assignments and practice mappings are preliminary; practitioner surveys, interviews, and industrial case studies are needed to evaluate applicability and effectiveness.
\end{abstract}


\maketitle
\section{Introduction}
Sixth-generation (6G) networks are expected to enable intelligent, distributed, and highly connected services, creating opportunities for software-intensive businesses \cite{ref01,ref05}. These opportunities also bring organizational demands: firms must adapt to changing customer needs, emerging business models and technologies, standards and regulation, and dependencies across the 6G ecosystem \cite{ref02,ref03,ref04}. In this study, \emph{6G software business readiness} means an organization's preparedness to develop, deliver, and sustain software-based products and services within these ecosystems. It includes technological capabilities, organizational processes, strategic and operational practices, and the ability to collaborate with operators, platform providers, software firms, and vertical industries.

Research on 6G examines enabling technologies—including artificial intelligence (AI), programmable networks, cloud--edge computing, and heterogeneous infrastructure—as well as new platforms, autonomous services, and data-driven business models \cite{ref01,ref02,ref03,ref18}. It also anticipates changes in value creation and capture among telecommunications operators, software providers, platforms, and vertical industries \cite{ref02,ref03,ref05,ref18}. However, technological advances alone cannot ensure sustainable participation. Organizations must also address interoperability, data governance, cybersecurity, specialized skills, investment, regulation, and sustainability \cite{ref01,ref04,ref19}. Existing research provides limited guidance on assessing readiness across these concerns or translating them into improvement priorities. An evidence-based model linking critical success factors (CSFs), critical challenges (CCHs), and practices is needed to connect readiness gaps with action.

To address this gap, we propose a preliminary \textit{6G Software Business Readiness Model (6G-SBRM)}, conceptually inspired by the staged maturity structure of the Capability Maturity Model Integration (CMMI) \cite{ref10} and factor-based models in other software engineering domains \cite{ref06,ref14,ref21}. Rather than transferring existing process areas or factor sets, 6G-SBRM derives its CSFs and CCHs from 6G-related academic and grey literature, organizes them into five progressive readiness levels, and associates practices with the factors. CMMI informs the progression structure, while 6G evidence informs the model content.

We developed the model through a multivocal literature review (MLR) and a focus-group review. The MLR synthesized success factors, challenges, and practices from academic and grey literature; the findings were consolidated and mapped, and critical factors were provisionally assigned to readiness levels. A five-member focus group reviewed these assignments and informed preliminary refinement. The model provides an initial framework for identifying readiness gaps and prioritizing improvement activities. Its applicability and effectiveness require further evaluation through practitioner surveys, expert interviews, and industrial case studies. This study addresses the following research questions:

\begingroup
\leftskip=1.5em
\parindent=0pt
\parskip=0pt
\textbf{RQ1.} What critical success factors and critical challenges associated with 6G software businesses can be identified through a multivocal literature review?\par
\textbf{RQ2.} What best practices can support the identified critical success factors and address the critical challenges in 6G software businesses?\par
\textbf{RQ3.} How can the identified critical success factors and critical challenges be systematically classified into progressively advancing organizational readiness levels?\par
\textbf{RQ4.} How can the identified best practices be mapped to the critical success factors and critical challenges to support organizational readiness improvement?\par
\textbf{RQ5.} How can the classified critical factors, mapped best practices, and focus-group feedback be integrated into a preliminary readiness model to support organizational readiness assessment and improvement in 6G software businesses?\par
\endgroup

\section{Background and Motivation}
Sixth-generation (6G) research describes a shift toward highly connected, intelligent, and distributed communications, supported by emerging network capabilities and new service configurations. Saad et al. survey anticipated applications, enabling technologies, and open research problems, while the \emph{White Paper on Business of 6G} examines the business ecosystem, stakeholder relationships, and sustainable value creation \cite{ref01,ref05}. The technology vision includes artificial intelligence, programmable networks, cloud--edge computing, and heterogeneous infrastructures, with applications spanning multiple industries \cite{ref01,ref18}. Together, these works establish the technological and commercial context for considering new software-intensive products and services.

A second body of work examines how value may be created and captured in 6G-related business ecosystems. Yrjölä et al. discuss value creation and capture from technological innovation, and Ahokangas et al. examine business models in 5G/6G mobile communications \cite{ref02,ref03}. Research on engineering platforms considers how modular services and platform relationships can support ecosystemic business models \cite{ref18}. Other studies broaden this perspective: work on European 6G innovation emphasizes an integrated innovation framework \cite{ref04}; Yang et al. use morphological analysis to organize the ecosystem around the 6G vision, stakeholders, relationships, and opportunities and challenges \cite{ref20}; and sustainability scenario research considers alternative futures across user experience, business, sustainability, and geopolitics \cite{ref19}. Taken together, these contributions describe complementary levels of the business environment: firm-level value propositions and platform relationships; ecosystem composition and interdependence; and sustainability-related uncertainty. They indicate that readiness spans internal capability and cross-actor coordination.

Software-engineering maturity models offer a complementary methodological foundation. CMMI organizes process improvement through staged maturity levels \cite{ref10}. It offers a progression logic, not a ready-made inventory of 6G business capabilities. Critical-success-factor research offers approaches for identifying conditions that contribute to success: Rockart focuses on executives’ critical information needs, Leidecker and Bruno discuss sources of success factors, and Caralli presents a method for enterprise security management \cite{ref11,ref12,ref15}. Empirical software process-improvement studies further examine organizational factors such as management support, staff involvement, training, and resource allocation, including in global development settings \cite{ref16,ref17}. These lines of work contribute useful concepts for selecting improvement priorities and structuring progression, although their factors are tied to the problems and settings they investigate.

Several domain-specific models show how those concepts can be combined. SPIIMM organizes success factors and barriers for software process-improvement initiatives in global software development into five maturity levels with associated practices \cite{ref14}. SRCMIMM integrates critical success factors, challenges, and practices for requirements-change management into a staged model, making it a close structural precedent for representing both enablers and barriers \cite{ref06}. SOPM focuses on vendor organizations moving from conventional outsourcing relationships toward partnerships and assesses partnership capabilities across five levels \cite{ref21}. These models share a development logic: they derive factors from domain evidence, arrange them into stages, and associate them with improvement guidance. Their assessment units differ: process-improvement initiatives, requirements-change activities, and vendor partnership capability. Their model-development approaches offer useful precedents for structuring an assessment, although the number of levels alone does not make their assessment content transferable to 6G software businesses.

The 6G software-business context combines concerns that those models address only separately: evolving network and software technologies, platform-based value creation, organizational capability, ecosystem coordination, interoperability, data governance, regulation, and sustainability. Some readiness conditions concern capabilities within an organization; others depend on shared interfaces, partner commitments, regulatory expectations, or how value is distributed across an ecosystem. Consequently, transferring an existing model's factors would not represent the full set of 6G-specific readiness conditions. The gap is therefore not a lack of maturity-model techniques; it is the absence of an evidence-informed readiness structure that connects 6G-specific success factors and challenges with staged organizational development and relevant practices. This gap motivates the development of 6G-SBRM. The next section explains the review and model-development procedures.
\vspace{-.05\baselineskip}
\section{Research Methodology}
\begin{figure}[t]
\centering
\includegraphics[width=\columnwidth,keepaspectratio]{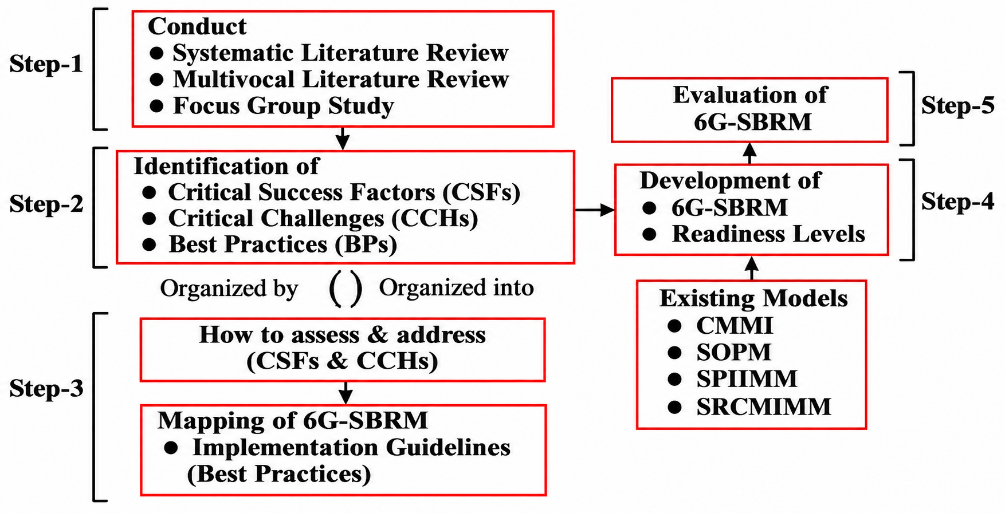}
\caption{Structure of the 6G-SBRM model}
\label{fig:method}
\Description{Structure of the 6G-SBRM research and development process.}
\end{figure}

This study develops the preliminary 6G-SBRM in two completed phases: (I) an MLR to identify success factors, challenges, and practices, and (II) synthesis and mapping of these findings, readiness-level classification, and focus-group review. The prior MLR on 6G software-business characteristics, opportunities, and challenges provides context \cite{zohaib2026mlr}. Figure~\ref{fig:method} summarizes the process. Questionnaire-based validation and industrial case studies are future work and outside the scope of these results. The process follows software engineering maturity-model precedents, including SPIIMM and SRCMIMM \cite{ref06,ref14}.

\subsection{Multivocal Literature Review}
The MLR combined academic and grey literature to capture research findings as well as industrial, technical, and policy perspectives relevant to an emerging 6G ecosystem \cite{ref05,ref07}. It followed software engineering review guidance \cite{ref13} and MLR recommendations \cite{ref07}, using the planning, conducting, and reporting stages. Planning established the review questions, information sources, search strategy, selection criteria, and extraction procedures. The review focused on (i) success factors for 6G software businesses, (ii) challenges affecting readiness, and (iii) practices that support success factors or address challenges.

During conducting, sources were screened against the selection criteria, and evidence about technology, organization, strategy, ecosystems, challenges, and practices was extracted. The findings were synthesized using qualitative thematic analysis principles \cite{ref08}: semantically similar items were consolidated while source identifiers were retained for traceability. Factor frequency counts distinct studies reporting an item; it indicates literature coverage, not criticality or causal impact. Reporting presents the resulting inventories and synthesis.

\subsection{Factor Synthesis, Practice Mapping, and Model Development}
The MLR findings were consolidated into broader CSFs and CCHs using domain relevance, potential strategic or operational consequences, and relevance to capability development, guided by critical-success-factor concepts \cite{ref11,ref12}. Frequency informed the synthesis but was not its sole criterion. CSFs represent capabilities or enabling conditions; CCHs represent barriers or constraints to readiness.

Practices were mapped to CSFs when they could support a capability and to CCHs when they could help address a challenge. The mapping permits many-to-many relationships. These literature-informed links are candidate improvement guidance, not evidence that a practice is effective in every context.

Following staged improvement principles in CMMI and factor-based precedents in SPIIMM and SRCMIMM \cite{ref06,ref10,ref14}, the research team provisionally assigned each critical factor to the readiness level representing its principal role in progression from awareness and experimentation to structured development, ecosystem integration, and optimization. The levels are 6G-specific and are not direct equivalents of CMMI ratings. An assignment highlights a factor's role in the proposed progression; it does not mean the factor matters only at that level.

A focus-group approach was used to examine conceptual relationships and identify potential inconsistencies in the emerging model, following guidance for empirical software engineering research~\cite{ref09}. The group comprised five participants: two authors and three external experts. The provisional classification developed by the research team served as the basis for discussion. Participants considered the appropriateness of factor assignments, their relevance to the corresponding readiness levels, and the coherence of the staged progression. Their feedback informed preliminary refinement of the factor classifications and their interpretation within the model. The review did not independently validate the best-practice mappings or establish industrial effectiveness; given the small group and exploratory scope, it represents preliminary conceptual refinement rather than comprehensive industrial validation. The resulting model integrates (i) five readiness levels, (ii) CSFs and CCHs assigned across them, and (iii) associated practices. It has no empirically calibrated thresholds, validated scoring criteria, or demonstrated performance outcomes.

Future practitioner surveys and industrial case studies will assess the relevance of factors and practices, the readiness-level assignments, and the model's feasibility and utility. These evaluations have not been conducted in this study; the present contribution is the MLR-based model construction and focus-group-informed preliminary refinement.

\section{Results}
This section reports the MLR inventories of success factors and challenges, their synthesis into proposed critical factors, and the associated best-practice mappings.

\subsection{Identified Success Factors and Challenges}
Normalization and semantic grouping of the MLR findings yielded 31 success factors and 19 challenges. Tables~\ref{tab:success} and~\ref{tab:challenge} report the complete inventories and the frequency ($f$) of distinct reviewed studies reporting each item. Frequency indicates literature coverage, not criticality or demonstrated effects on organizational performance.

The most frequently reported success factor was Strategic Collaboration Platforms (SF5; $f=48$), followed by Effective Resource Management (SF11; $f=37$), Public/Private Strategic Partnerships (SF25; $f=37$), and Stakeholder Management (SF7; $f=36$). AI and IoT Integration Platforms and Personalized User Experience were also frequently reported (SF19 and SF28; $f=24$ each), alongside Personalized Services (SF12; $f=23$) and Continuous Innovation (SF3; $f=21$). The pattern highlights both ecosystem coordination and the technical and market-facing capabilities discussed in the literature; frequency alone does not establish comparative importance.

Adhering to Regulations (CH10; $f=76$), Costs and Funding (CH3; $f=76$), and Ensuring Trust and Privacy (CH9; $f=75$) were the most frequently reported challenges. Managing Complexity (CH17; $f=47$), Achieving Interoperability (CH7; $f=42$), Spectrum Allocation (CH6; $f=41$), and energy consumption (CH15; $f=36$) also appear prominently. Together, these findings indicate that the reported challenges span governance, finance, trust, technical integration, and sustainability; they cannot be addressed through technical development alone.

\begin{table}[!t]
\centering
\centering
\caption{Success factors identified through the MLR}
\label{tab:success}
\scriptsize
\begin{tabularx}{\columnwidth}{@{}p{0.15\linewidth}X p{0.08\linewidth}@{}}
\toprule
\textbf{ID} & \textbf{Factor} & \textbf{$f$} \\
\midrule
SF1 & User-Centric Design & 13 \\
SF2 & Adoption and Usability Programs & 22 \\
SF3 & Continuous Innovation & 21 \\
SF4 & Value Sharing Models & 17 \\
SF5 & Strategic Collaboration Platforms & 48 \\
SF6 & Shared Value Creation & 6 \\
SF7 & Stakeholder Management & 36 \\
SF8 & Ensuring Scalability & 9 \\
SF9 & Ensuring Service Quality and Coverage & 9 \\
SF10 & Developing Strategic Models and Platforms & 22 \\
SF11 & Effective Resource Management & 37 \\
SF12 & Personalized Services & 23 \\
SF13 & Advanced Infrastructure Development & 1 \\
SF14 & Advanced Blockchain and Quantum Encryption & 22 \\
SF15 & Reliable Software-Defined Connectivity & 1 \\
SF16 & 6G Infrastructure Management Software & 4 \\
SF17 & Spectrum Management Algorithms & 10 \\
SF18 & Real-Time Data Processing and Analytics & 3 \\
SF19 & AI and IoT Integration Platforms & 24 \\
SF20 & Edge Computing Solutions & 1 \\
SF21 & Autonomous Network Management Systems & 1 \\
SF22 & Efficient Resource Optimization Software & 6 \\
SF23 & Energy-Efficient Software Technologies & 2 \\
SF24 & Clear Vision for 6G Software Development & 1 \\
SF25 & Public/Private Strategic Partnerships & 37 \\
SF26 & Market Trend Analysis & 2 \\
SF27 & Customer-Centric Software Solutions & 4 \\
SF28 & Personalized User Experience & 24 \\
SF29 & Scalable Software Architectures & 6 \\
SF30 & Comprehensive Data Management Solutions & 10 \\
SF31 & Network Optimization Software & 2 \\
\bottomrule
\end{tabularx}
\end{table}

\begin{table}[!t]
\centering
\caption{Challenges identified through the MLR}
\label{tab:challenge}
\scriptsize
\begin{tabularx}{\columnwidth}{@{}p{0.15\linewidth}X p{0.08\linewidth}@{}}
\toprule
\textbf{ID} & \textbf{Challenge} & \textbf{$f$} \\
\midrule
CH1 & Network Convergence Barriers & 9 \\
CH2 & Market Competition and Customer Adoption Uncertainty & 9 \\
CH3 & Funding and Cost Constraints & 76 \\
CH4 & Limitations in Supporting High-Frequency THz Communications & 6 \\
CH5 & Bandwidth Management Constraints & 4 \\
CH6 & Spectrum Allocation Constraints & 41 \\
CH7 & Interoperability Barriers & 42 \\
CH8 & Security Threats and Attacks & 24 \\
CH9 & Trust and Privacy Concerns & 75 \\
CH10 & Regulatory Compliance Burden & 76 \\
CH11 & Standardization and Policy Implementation Gaps & 18 \\
CH12 & Shortage of 6G-Related Skills & 1 \\
CH13 & Technology Development and Implementation Barriers & 16 \\
CH14 & Massive-Connectivity Scaling Challenges & 6 \\
CH15 & High Energy Consumption in 6G Software and Network Services & 19 \\
CH16 & Environmental Sustainability and Impact Concerns & 10 \\
CH17 & 6G System Complexity & 47 \\
CH18 & Security Securing Autonomous Vehicles & 7 \\
CH19 & 6G Compatibility and Integration Barriers & 4 \\
\bottomrule
\end{tabularx}
\end{table}

\subsection{Selected Critical Success Factors and Challenges}
The MLR inventory was synthesized into higher-level constructs relevant to organizational readiness. This synthesis considered domain relevance, potential strategic or operational consequences, and suitability for representing readiness conditions; literature frequency was supporting rather than decisive evidence. Table~\ref{tab:table3} presents nine proposed critical success factors (CSFs) and eleven critical challenges (CCHs). Because several constructs integrate related source codes, their criticality remains provisional pending practitioner-based assessment.

\begin{table*}[t]
\centering
\caption{Proposed critical success factors and challenges for 6G software businesses}
\label{tab:table3}
\scriptsize
\begin{tabularx}{\textwidth}{p{0.07\textwidth}X p{0.07\textwidth}X}
\toprule
\textbf{S. No.} & \textbf{Critical Success Factors} & \textbf{S. No.} & Critical Challenges \\
\midrule
CSF1 & 6G Software Innovation and Evolution & CCH1 & 6G Software Business Model Uncertainty \\
CSF2 & Strategic Ecosystem Collaboration & CCH2 & Lack of Standardization and Interoperability \\
CSF3 & AI-Driven 6G Software Development & CCH3 & Regulatory Compliance Complexity \\
CSF4 & Advanced Data Management and Analytics & CCH4 & Limited 6G Software Engineering Expertise \\
CSF5 & Cloud–Edge Software Infrastructure & CCH5 & Technological Complexity of AI–IoT Software Integration \\
CSF6 & Platform-Based 6G Software Business Models & CCH6 & Data Governance and Ownership Challenges \\
CSF7 & Security and Privacy by Design & CCH7 & Software Scalability and Performance Constraints \\
CSF8 & Reliable and Scalable 6G Software Services & CCH8 & 6G Software Ecosystem Complexity \\
CSF9 & User-Centric 6G Software Services & CCH9 & 6G Software Security and Privacy Risks \\
— & — & CCH10 & Software Development Cost Constraints \\
— & — & CCH11 & High Energy Consumption and Sustainability Challenges \\
\bottomrule
\end{tabularx}
\end{table*}
The proposed CSFs encompass strategic orientation (CSF1–CSF2), AI-enabled and data-intensive software engineering (CSF3–CSF5), trustworthy ecosystem participation (CSF6–CSF7), and reliable, user-oriented services (CSF8–CSF9). The CCHs span business-model uncertainty, interoperability and regulation, expertise and integration, data governance and performance, ecosystem coordination and security, and cost and sustainability. Thus, organizational readiness is represented by interacting business and technical dimensions. The side-by-side arrangement in Table~\ref{tab:table3} is for presentation only: factors in the same row are not necessarily direct counterparts.

\subsection{Mapping Best Practices to Critical Factors}
The MLR identified 27 candidate best practices. The research team mapped practices to critical factors according to their potential to strengthen enabling capabilities or mitigate identified challenges. The complete mappings are provided as \SupplementaryTables{}. Of the 27 practices, 25 are included in the core mappings; P3 (blockchain-based trust) and P12 (spectrum-related practice) remain context-dependent options. These mappings are conceptual guidance, and their implementation effectiveness has not been evaluated.

\paragraph{Patterns in the core mappings.} Across the 25 core practices, the \SupplementaryTables{} contain 52 practice-to-CSF links and 54 practice-to-CCH links (106 associations in total). Several practices recur across different readiness needs. P21, collaborative multi-stakeholder development, is mapped to CSF1, CSF2, and CSF6, and to CCH1, CCH2, CCH4, and CCH8. These links connect innovation and platform collaboration with business-model uncertainty, interoperability, expertise, and ecosystem complexity. P18, flexible and modular 6G software architecture, appears under CSF3, CSF5, CSF6, and CSF8, and under CCH2, CCH5, CCH7, and CCH8, linking architectural practices with AI--IoT integration, cloud--edge infrastructure, and scalability concerns. P26, analytics-based network and service monitoring, appears in five CSF mappings and three CCH mappings, including performance, security, and sustainability concerns. P25, advanced data management and analytics, appears in three CSF and three CCH mappings, spanning AI-driven development, data management and security, and integration, governance, and privacy challenges. These examples show that the core mappings are many-to-many: a practice may support several capabilities and address multiple challenges. The link counts describe mapping breadth, not practice priority or demonstrated effectiveness.

\section{Development of the 6G Software Business Readiness Model}
This section explains how the MLR-derived critical factors were organized into the preliminary 6G-SBRM. It introduces the CMMI-inspired staged structure, presents the focus-group-reviewed factor allocation, explains the rationale for each readiness level, and shows the proposed model.

\subsection{CMMI-Inspired Staged Readiness Structure}
The Capability Maturity Model Integration (CMMI) provides an established staged approach for organizing process improvement across five maturity levels: Initial, Managed, Defined, Quantitatively Managed, and Optimizing \cite{ref10}. These levels express progressively more systematic organizational process capabilities. Drawing on this organizing principle, and on the factor-based precedents of SPIIMM \cite{ref14} and SRCMIMM \cite{ref06}, 6G-SBRM adopts a five-level architecture without transferring CMMI process areas or treating 6G-SBRM ratings as equivalent to formal CMMI maturity assessments.

The proposed levels—Awareness, Experimentation, Structured Development, Ecosystem Integration, and Optimization—are intended to capture an increasingly developed set of business and software engineering capabilities. Their relationship to CMMI is a conceptual adaptation of staged improvement, not a one-to-one transfer of process requirements or an assertion of CMMI-equivalent assessment status.

\subsection{Focus-Group-Informed Mapping of Critical Factors to Readiness Levels}
The research team provisionally assigned each critical factor based on its conceptual characteristics, relevance to organizational capability development, and anticipated contribution to progressive readiness improvement. The five-member focus group reviewed the appropriateness of the assignments, their relevance to the corresponding readiness levels, and the coherence of the progression. Feedback informed preliminary refinement of the factor classifications and their interpretation within the model. Table~\ref{tab:table4} presents the resulting preliminary assignments. Placement indicates a factor's principal role in the proposed progression, not that it matters only at that level.

\begin{table}[!t]
\centering
\caption{Mapping of critical factors to proposed 6G-SBRM readiness levels}
\label{tab:table4}
\scriptsize
\setlength{\tabcolsep}{2.5pt}
\begin{tabularx}{\columnwidth}{@{}p{0.28\columnwidth}p{0.31\columnwidth}X@{}}
\toprule
\textbf{Readiness level} & \textbf{Critical success factors} & \textbf{Critical challenges} \\
\midrule
Level 1 (Awareness) & CSF1, CSF2 & CCH1, CCH2, CCH3 \\
Level 2 (Experimentation) & CSF3 & CCH4, CCH5 \\
Level 3 (Structured Development) & CSF4, CSF5 & CCH6, CCH7 \\
Level 4 (Ecosystem Integration) & CSF6, CSF7 & CCH8, CCH9 \\
Level 5 (Optimization) & CSF8, CSF9 & CCH10, CCH11 \\
\bottomrule
\end{tabularx}
\end{table}
\subsection{Rationale for Readiness-Level Classification}
The identified CSFs and CCHs were mapped to the five CMMI-inspired readiness levels through the focus-group review. The classification considered each factor's relevance to organizational capabilities and its contribution to progressive readiness development in 6G software businesses. The following paragraphs explain the rationale for the assignments in Table~\ref{tab:table4}.

\paragraph{\textbf{\textit{\underline{Level 1 — Awareness.}}}} This level concerns whether an organization recognizes the opportunities, constraints, and partnerships shaping 6G software businesses. CSF1 captures the need to track technological developments and identify potential software offerings; CSF2 reflects the value of early ecosystem relationships for accessing knowledge, complementary competencies, and prospective partners. CCH1–CCH3—business-model uncertainty, standardization and interoperability gaps, and regulatory complexity—are assigned here because organizations need to understand these external conditions before committing to a development or business path. Early awareness supports informed strategic choices.

\paragraph{\textbf{\textit{\underline{Level 2 — Experimentation.}}}} Experimentation concerns exploring opportunities through prototypes, pilots, and feasibility assessments. CSF3 represents the exploration of AI-driven 6G software capabilities before organizations establish repeatable production processes. CCH4 and CCH5—limited engineering expertise and the complexity of AI–IoT integration—may constrain feasibility, integration, and learning during these activities. Developing skills, using modular designs, and conducting controlled pilots can help organizations learn about technical and business assumptions before scaling their investment.

\paragraph{\textbf{\textit{\underline{Level 3 — Structured Development.}}}} This level marks the transition from isolated experiments to repeatable engineering capabilities. CSF4 and CSF5 address the data management, analytics, and cloud–edge infrastructure needed to develop and operate distributed 6G services systematically. CCH6 becomes salient as data move across services and stakeholders, raising governance and ownership questions. CCH7 reflects scalability and performance constraints that become more visible when experimental solutions are prepared for broader deployment. Their placement emphasizes the need for systematic controls as experimental solutions move toward broader deployment.

\paragraph{\textbf{\textit{\underline{Level 4 — Ecosystem Integration.}}}} This level extends capability beyond internal development toward platform-based, cross-organizational service delivery. CSF6 reflects the need for interoperable services, coordinated interfaces, and established partner relationships to implement platform-based business models. CSF7 supports trustworthy information exchange across organizational boundaries. CCH8 and CCH9 represent the dependencies and security and privacy exposure associated with interconnected services and multi-actor environments. Their placement highlights the additional assurance required when services are integrated across an ecosystem.
\paragraph{\textbf{\textit{\underline{Level 5 — Optimization.}}}} Optimization concerns sustained improvement after operational capabilities and ecosystem participation are established. CSF8 and CSF9 capture reliable, scalable service delivery and continued attention to user value through monitoring, feedback, and service refinement. CCH10 and CCH11 address development cost and energy use, which require ongoing measurement and balancing against service quality and sustainability goals. Their assignment emphasizes continuous measurement and optimization rather than first-time recognition.

The sequence is a conceptual proposition, not a validated path followed by all organizations. The focus-group review was preliminary; practitioner surveys and industrial case studies are needed to assess the relevance, ordering, and practical usefulness of the levels.

\subsection{Preliminary Five-Level 6G-SBRM}

\begin{figure*}[!t]
\centering
\includegraphics[width=0.60\textwidth,height=0.40\textheight,keepaspectratio]{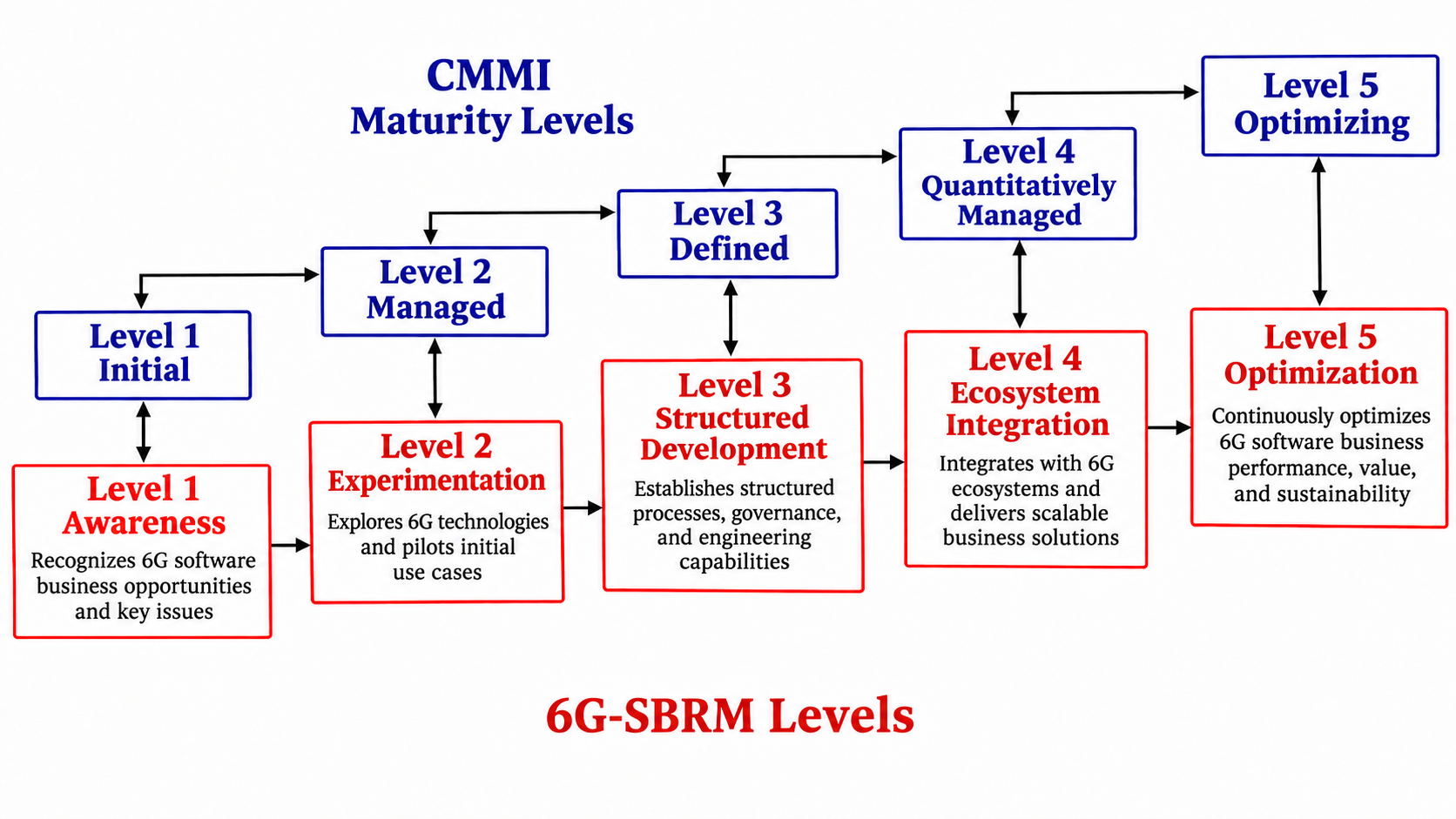}
\caption{Proposed five-level 6G-SBRM with mapped critical success factors and challenges.}
\label{fig:sbrm}
\Description{Updated full-width diagram of the five 6G-SBRM readiness levels.}
\end{figure*}

Figure~\ref{fig:sbrm} illustrates the proposed five-level 6G Software Business Readiness Model (6G-SBRM), developed by integrating the identified critical success factors (CSFs), critical challenges (CCHs), and associated best practices into a structured readiness framework. Inspired by CMMI's staged improvement principles, the model comprises five levels: \textbf{Awareness, Experimentation, Structured Development, Ecosystem Integration, and Optimization}. Unlike CMMI, 6G-SBRM addresses technological, organizational, business, and ecosystem-related readiness requirements specific to emerging 6G software businesses. Its levels represent a conceptual adaptation rather than direct equivalents of CMMI maturity ratings.

The model integrates three components. \textbf{First, readiness levels} represent progressive capability development, from recognizing 6G opportunities to establishing systematic engineering processes, integrating business ecosystems, and continuously improving software services. \textbf{Second, CSFs and CCHs} represent the enabling capabilities and potential barriers associated with each level. Table~4 presents the primary assignments of nine CSFs and eleven CCHs, informed by the focus-group review. These assignments indicate each factor's principal role in the proposed progression without limiting its relevance to a single level. \textbf{Third, associated best practices} provide candidate actions for strengthening capabilities and addressing challenges. Supplementary Tables~S1 and~S2 present 52 practice-to-CSF and 54 practice-to-CCH associations, demonstrating the many-to-many relationships between critical factors and improvement practices.

The proposed 6G-SBRM provides an initial basis for examining organizational capabilities, identifying readiness gaps, and prioritizing improvement activities according to organizational needs and ecosystem roles. However, the model remains preliminary, as formal assessment criteria, scoring mechanisms, and progression thresholds have not yet been established. Further practitioner validation and industrial case studies are required to evaluate its applicability and practical utility.
.

\section{Discussion}
This study presents a preliminary 6G Software Business Readiness Model (6G-SBRM) developed by integrating MLR-derived critical success factors, critical challenges, and associated best practices into a CMMI-inspired readiness structure. The findings provide insights into the multidimensional nature of organizational readiness for emerging 6G software businesses and offer an initial foundation for systematic capability development. This section discusses the key findings, research and practical implications, and threats to validity.

\subsection{Key Findings and Takeaways}
\textit{First, organizational readiness for 6G software businesses requires the integration of technological, organizational, and business capabilities.} The MLR findings reveal that successful participation in emerging 6G ecosystems depends not only on technological innovation but also on strategic collaboration, resource management, stakeholder engagement, and organizational adaptability. Similarly, regulatory compliance, financial constraints, interoperability, security and privacy, and technological complexity represent important challenges. These findings are consistent with existing research emphasizing ecosystem collaboration, business-model innovation, and value creation in 6G environments \cite{ref02,ref03,ref04,ref05,ref18,ref19,ref20}. Thus, 6G software business readiness should be approached as a multidimensional organizational concern rather than solely a technological challenge.

\textit{Second, mapping best practices to critical factors provides actionable guidance for organizational readiness improvement}. The MLR identified 27 best practices, of which 25 were included in the core mappings against the nine proposed critical success factors and eleven critical challenges. The mappings indicate that practices such as collaborative software development, interoperability management, security and privacy by design, continuous monitoring, and resource optimization may support multiple organizational capabilities and address several challenges. This interdependence suggests that organizational readiness improvement may require coordinated technical and managerial activities rather than isolated interventions. However, the proposed mappings remain literature-informed conceptual associations, and their practical effectiveness has not yet been established.

\textit{Third, the proposed 6G-SBRM provides a structured progression for organizing organizational readiness requirements.} Drawing on the staged maturity principles of CMMI \cite{ref10} and methodological precedents from SPIIMM \cite{ref14} and SRCMIMM \cite{ref06}, the critical factors were organized into five readiness levels: Awareness, Experimentation, Structured Development, Ecosystem Integration, and Optimization. A five-member focus group reviewed the proposed factor assignments and informed their preliminary refinement. The resulting model provides a progression from recognizing emerging business opportunities and exploring technological solutions toward establishing structured engineering capabilities, integrating ecosystem relationships, and continuously improving software services. Unlike existing process-oriented maturity models, 6G-SBRM combines software engineering, business, and ecosystem-related considerations within a domain-specific readiness structure. Nevertheless, the proposed progression remains conceptual and requires further empirical evaluation.

\textit{A further implication concerns how the evidence is interpreted.} The inventory frequencies and readiness-level assignments serve different purposes. For example, Adhering to Regulations (CH10; $f=94$) is the most frequently reported challenge, while Table~\ref{tab:table4} assigns its synthesized regulatory-compliance construct to the Awareness level. This placement identifies an early point for organizational attention; it does not imply that regulation ceases to matter later. Likewise, frequency counts show how often an item appears in the reviewed literature, not its severity, causal impact, or priority for every organization. The model should therefore be read as a structured way to discuss capability development, not as a ranking of concerns or a universal sequence. Practitioners should interpret the assignments in light of their business scope, ecosystem role, and dependencies among factors.

\subsection{Implications for Research and Practice}
\textbf{\underline{Implications for research}}\textbf{:} This study extends factor-based maturity and readiness-model development approaches to the emerging domain of 6G software businesses. Existing models, such as SPIIMM \cite{ref14} and SRCMIMM \cite{ref06}, focus on specific software engineering processes, whereas 6G-SBRM integrates technological, organizational, strategic, and ecosystem-related readiness considerations. The proposed model provides a foundation for examining the relationships among critical factors, associated practices, and progressive organizational capability development. Future studies can empirically investigate the relevance of the identified factors, the suitability of their readiness-level assignments, and the effectiveness of associated practices. These investigations can also support the development of measurable organizational readiness indicators and assessment criteria.

\textbf{\underline{Implications for practice}}\textbf{:} The proposed 6G-SBRM offers an initial framework for software organizations seeking to understand their preparedness for emerging 6G software business opportunities. The identified critical success factors and challenges provide a basis for examining organizational capabilities and potential barriers, while the mapped best practices offer candidate actions for addressing improvement needs. The five readiness levels may support organizational discussions concerning capability development, strategic priorities, ecosystem collaboration, and continuous improvement. However, the model should currently be applied as exploratory guidance rather than a validated organizational assessment instrument, as its effectiveness and practical applicability have not yet been empirically established.
As an exploratory application, an organization could use the model in a facilitated review: define the 6G business scope and relevant ecosystem actors; discuss each assigned CSF and CCH against available evidence; record capability gaps and dependencies; and consult the supplementary mappings to identify candidate practices for an improvement roadmap. The level assignments should guide discussion about capability needs, not be interpreted as a score or certification. This suggested use is not a validated assessment procedure; case studies are needed to examine its suitability across different organizational roles.

\subsection{Threats to Validity}
Several threats to validity should be considered when interpreting the findings. Since this study is a secondary study, we frame these limitations around review-specific concerns in study selection, data validity, and research validity, following guidance developed for software engineering secondary studies~\cite{ref22}. \textbf{\underline{Construct validity}} may be affected by the identification, interpretation, and consolidation of success factors, challenges, and best practices from academic and grey literature. Although semantically equivalent findings were consolidated and original source identifiers retained for traceability, the synthesis involved interpretive judgments. Some critical factors also represent broader conceptual constructs derived from related findings rather than direct representations of individual extracted factors. Moreover, literature frequency indicates research prominence rather than empirical criticality, which requires subsequent practitioner validation.

\textbf{\underline{Researcher bias and methodological reliability}} represent additional concerns. The selection of critical factors, mapping of associated best practices, and classification into readiness levels involved qualitative judgments that may influence the proposed model structure. A five-member focus group, comprising two authors and three external experts, reviewed the preliminary factor assignments. However, the limited participant group, possible author influence, and exploratory nature of the review constrain the strength of the resulting evidence. Furthermore, the focus-group review primarily concerned readiness-level classification and did not independently establish the suitability or effectiveness of the proposed best-practice mappings.

\textbf{\underline{External validity and transferability}} are limited by the emerging nature of 6G software businesses and the absence of industrial evaluation. The relevance of individual critical factors, associated practices, and readiness-level assignments may differ across software vendors, telecommunications operators, platform providers, and other ecosystem participants. Additionally, the inclusion of grey literature introduces potential variation in source quality, reporting rigor, and evidence reliability, which may affect the generalizability of the synthesized findings.

To address these limitations, future research will conduct practitioner questionnaire surveys and semi-structured interviews to validate and refine the identified critical factors, best-practice mappings, and readiness-level classifications. Subsequent industrial case studies will assess the model's feasibility, usability, and practical utility across different organizational contexts. Until these evaluations are completed, the proposed 6G-SBRM should be regarded as a preliminary, evidence-informed framework for organizational readiness assessment and improvement planning.

\section{Conclusion and Future Work}
This study developed a preliminary 6G Software Business Readiness Model (6G-SBRM) through a multivocal literature review and focus-group study. The review identified 31 success factors and 19 challenges, synthesized into nine critical success factors (CSFs) and eleven critical challenges (CCHs). It also yielded 27 best practices, of which 25 were mapped to the critical factors as candidate improvement guidance.

Drawing on CMMI-inspired staged improvement principles, the critical factors were classified into five proposed levels: Awareness, Experimentation, Structured Development, Ecosystem Integration, and Optimization. A five-member focus group reviewed the assignments and informed their preliminary refinement. The resulting model links 6G-specific readiness requirements to a staged capability-development structure while retaining the associated practices in supplementary material for use and review.

The model remains preliminary: neither the readiness-level assignments nor the practice mappings have been validated in industrial settings. Future practitioner surveys and interviews should assess the relevance and clarity of the factors and assignments; subsequent case studies can examine how organizations use the model to identify gaps, prioritize candidate actions, and refine their readiness roadmaps.

\balance

\bibliographystyle{ACM-Reference-Format}
\bibliography{references}

@misc{zohaib2026mlr,
  author        = {Zohaib, Muhammad and Akbar, Azeem and Hyrynsalmi, Sami and Hamza, Muhammad},
  title         = {From {6G} Capabilities to Software-Business Value: A Multivocal Review of Characteristics, Opportunities, Challenges},
  year          = {2026},
  eprint        = {2611.27675},
  archivePrefix = {arXiv},
  primaryClass  = {cs.SE},
  doi           = {10.48550/arXiv.2611.27675},
  url           = {https://arxiv.org/abs/2611.27675}
}

@ARTICLE{ref01,
  author   = {Saad, Walid and Bennis, Mehdi and Chen, Mingzhe},
  journal  = {IEEE Network},
  title    = {A Vision of 6G Wireless Systems: Applications, Trends, Technologies, and Open Research Problems},
  year     = {2020},
  volume   = {34},
  number   = {3},
  pages    = {134--142},
  doi      = {10.1109/MNET.001.1900287}
}

@ARTICLE{ref02,
  author   = {Yrjölä, Seppo and Ahokangas, Petri and Matinmikko-Blue, Marja},
  journal  = {IEEE Access},
  title    = {Value Creation and Capture from Technology Innovation in the {6G} Era},
  year     = {2022},
  volume   = {10},
  pages    = {16299--16319},
  doi      = {10.1109/ACCESS.2022.3149590}
}

@INCOLLECTION{ref03,
  author    = {Ahokangas, Petri and Aagaard, Annabeth and Atkova, Irina and Yrj{"o}l{"a}, Seppo and Matinmikko-Blue, Marja},
  editor    = {Ahokangas, Petri and Aagaard, Annabeth},
  title     = {Business Models in {5G/6G} Mobile Communications},
  booktitle = {The Changing World of Mobile Communications},
  publisher = {Palgrave Macmillan},
  address   = {Cham},
  year      = {2024},
  pages     = {137--165},
  doi       = {10.1007/978-3-031-33191-6_6},
  url       = {https://doi.org/10.1007/978-3-031-33191-6_6}
}

@ARTICLE{ref04,
  author   = {Ahokangas, Petri and Gisca, Oxana and Matinmikko-Blue, Marja and Yrjölä, Seppo and Gordon, Jillian},
  journal  = {Telecommunications Policy},
  title    = {Toward an Integrated Framework for Developing European {6G} Innovation},
  year     = {2023},
  volume   = {47},
  number   = {9},
  pages    = {102641},
  doi      = {10.1016/j.telpol.2023.102641}
}

@BOOK{ref05,
  editor    = {Yrj{"o}l{"a}, Seppo and Ahokangas, Petri and Matinmikko-Blue, Marja},
  title     = {White Paper on Business of {6G}},
  series    = {6G Research Visions},
  number    = {3},
  publisher = {University of Oulu},
  address   = {Oulu, Finland},
  year      = {2020},
  url       = {https://oulurepo.oulu.fi/handle/10024/36423}
}

@ARTICLE{ref06,
  author  = {Akbar, M. A. and Khan, A. A. and Mahmood, S. and Mishra, A.},
  title   = {{SRCMIMM}: The Software Requirements Change Management and Implementation Maturity Model in the Domain of Global Software Development Industry},
  journal = {Information Technology and Management},
  year    = {2023},
  volume  = {24},
  pages   = {195--219},
  doi     = {10.1007/s10799-022-00364-w}
}

@ARTICLE{ref07,
  author   = {Garousi, Vahid and Felderer, Michael and Mäntylä, Mika V.},
  title    = {Guidelines for Including Grey Literature and Conducting Multivocal Literature Reviews in Software Engineering},
  journal  = {Information and Software Technology},
  year     = {2019},
  volume   = {106},
  pages    = {101--121},
  issn     = {0950-5849},
  doi      = {10.1016/j.infsof.2018.09.006},
  url      = {https://www.sciencedirect.com/science/article/pii/S0950584918301939}
}

@INCOLLECTION{ref09,
  author    = {Kontio, Jyrki and Bragge, Johanna and Lehtola, Laura},
  editor    = {Shull, Forrest and Singer, Janice and Sj{"o}berg, Dag I. K.},
  title     = {The Focus Group Method as an Empirical Tool in Software Engineering},
  booktitle = {Guide to Advanced Empirical Software Engineering},
  year      = {2008},
  publisher = {Springer London},
  address   = {London},
  pages     = {93--116},
  isbn      = {978-1-84800-044-5},
  doi       = {10.1007/978-1-84800-044-5_4},
  url       = {https://doi.org/10.1007/978-1-84800-044-5_4}
}

@ARTICLE{ref12,
  author   = {Leidecker, Joel K. and Bruno, Albert V.},
  title    = {Identifying and Using Critical Success Factors},
  journal  = {Long Range Planning},
  year     = {1984},
  volume   = {17},
  number   = {1},
  pages    = {23--32},
  issn     = {0024-6301},
  doi      = {10.1016/0024-6301(84)90163-8},
  url      = {https://www.sciencedirect.com/science/article/pii/0024630184901638}
}

@TECHREPORT{ref13,
  author      = {Kitchenham, Barbara and Charters, Stuart},
  title       = {Guidelines for Performing Systematic Literature Reviews in Software Engineering},
  type        = {EBSE Technical Report},
  number      = {EBSE-2007-01},
  institution = {Software Engineering Group, School of Computer Science and Mathematics, Keele University, and Department of Computer Science, University of Durham},
  address     = {Keele and Durham, United Kingdom},
  year        = {2007},
  url         = {https://www.elsevier.com/__data/promis_misc/525444systematicreviewsguide.pdf}
}

@ARTICLE{ref14,
  author   = {Khan, Arif Ali and Keung, Jacky W. and {Fazal-E-Amin} and Abdullah-Al-Wadud, M.},
  journal  = {IEEE Access},
  title    = {{SPIIMM}: Toward a Model for Software Process Improvement Implementation and Management in Global Software Development},
  year     = {2017},
  volume   = {5},
  pages    = {13720--13741},
  doi      = {10.1109/ACCESS.2017.2728603}
}

@TECHREPORT{ref15,
  author      = {Caralli, Richard A. and Stevens, James F. and Willke, Barbara J. and Wilson, William R.},
  title       = {The Critical Success Factor Method: Establishing a Foundation for Enterprise Security Management},
  institution = {Software Engineering Institute, Carnegie Mellon University},
  number      = {CMU/SEI-2004-TR-010},
  year        = {2004}
}

@ARTICLE{ref16,
  author   = {Niazi, Mahmood and Wilson, David and Zowghi, Didar},
  title    = {Critical Success Factors for Software Process Improvement Implementation: An Empirical Study},
  journal  = {Software Process: Improvement and Practice},
  year     = {2006},
  volume   = {11},
  number   = {2},
  pages    = {193--211},
  doi      = {10.1002/spip.261},
  url      = {https://onlinelibrary.wiley.com/doi/abs/10.1002/spip.261}
}

@ARTICLE{ref17,
  author   = {Khan, Arif Ali and Keung, Jacky and Hussain, Shahid and Niazi, Mahmood and Kieffer, Suzanne},
  title    = {Systematic Literature Study for Dimensional Classification of Success Factors Affecting Process Improvement in Global Software Development: Client--Vendor Perspective},
  journal  = {IET Software},
  year     = {2018},
  volume   = {12},
  number   = {4},
  pages    = {333--344},
  doi      = {10.1049/iet-sen.2018.0010},
  url      = {https://ietresearch.onlinelibrary.wiley.com/doi/abs/10.1049/iet-sen.2018.0010}
}

@INPROCEEDINGS{ref18,
  author    = {Yrj{"o}l{"a}, Seppo and Matinmikko-Blue, Marja and Ahokangas, Petri},
  title     = {How Could 6G Transform Engineering Platforms Towards Ecosystemic Business Models?},
  booktitle = {2020 2nd 6G Wireless Summit (6G SUMMIT)},
  year      = {2020},
  address   = {Levi, Finland},
  publisher = {IEEE},
  pages     = {1--5},
  doi       = {10.1109/6GSUMMIT49458.2020.9083737}
}

@ARTICLE{ref19,
  author   = {Yrjölä, Seppo and Ahokangas, Petri and Matinmikko-Blue, Marja},
  title    = {Sustainability as a Challenge and Driver for Novel Ecosystemic 6G Business Scenarios},
  journal  = {Sustainability},
  year     = {2020},
  volume   = {12},
  number   = {21},
  pages    = {8951},
  issn     = {2071-1050},
  doi      = {10.3390/su12218951},
  url      = {https://www.mdpi.com/2071-1050/12/21/8951}
}

@INPROCEEDINGS{ref20,
  author    = {Yang, Nan and Siemon, Dominik and Hyrynsalmi, Sami},
  title     = {Modeling 6G Software Business Ecosystem: A Look Ahead},
  booktitle = {Proceedings of the 7th ACM/IEEE International Workshop on Software-Intensive Business},
  year      = {2024},
  publisher = {Association for Computing Machinery},
  address   = {New York, NY, USA},
  pages     = {64--71},
  isbn      = {979-8-4007-0571-7},
  doi       = {10.1145/3643690.3648243},
  url       = {https://doi.org/10.1145/3643690.3648243},
  series    = {IWSiB '24}
}

@INPROCEEDINGS{ref08,
  author    = {Cruzes, Daniela S. and Dyb{"a}, Tore},
  title     = {Recommended Steps for Thematic Synthesis in Software Engineering},
  booktitle = {2011 International Symposium on Empirical Software Engineering and Measurement},
  year      = {2011},
  address   = {Banff, AB, Canada},
  publisher = {IEEE},
  pages     = {275--284},
  doi       = {10.1109/ESEM.2011.36}
}

@TECHREPORT{ref10,
  author      = {{CMMI Product Team}},
  title       = {{CMMI} for Development, Version 1.3},
  institution = {Software Engineering Institute, Carnegie Mellon University},
  address     = {Pittsburgh, PA},
  year        = {2010}
}

@ARTICLE{ref11,
  author  = {Rockart, John F.},
  title   = {Chief Executives Define Their Own Data Needs},
  journal = {Harvard Business Review},
  year    = {1979},
  volume  = {57},
  number  = {2},
  pages   = {81--93}
}

@ARTICLE{ref21,
  author   = {Ali, Sikandar and Khan, Siffat Ullah},
  title    = {Software Outsourcing Partnership Model: An Evaluation Framework for Vendor Organizations},
  journal  = {Journal of Systems and Software},
  year     = {2016},
  volume   = {117},
  pages    = {402--425},
  issn     = {0164-1212},
  doi      = {10.1016/j.jss.2016.03.069},
  url      = {https://www.sciencedirect.com/science/article/pii/S016412121630019X}
}

@ARTICLE{ref22,
  author   = {Ampatzoglou, Apostolos and Bibi, Stamatia and Avgeriou, Paris and Verbeek, Marijn and Chatzigeorgiou, Alexander},
  title    = {Identifying, Categorizing and Mitigating Threats to Validity in Software Engineering Secondary Studies},
  journal  = {Information and Software Technology},
  year     = {2019},
  volume   = {106},
  pages    = {201--230},
  doi      = {10.1016/j.infsof.2018.10.006}
}

\end{document}